\pdfoutput=1
\documentclass[11pt]{article}
\usepackage[letterpaper,left=1.15in,right=1.15in,top=1in,bottom=1.1in]{geometry}
\usepackage[T1]{fontenc}
\usepackage[utf8]{inputenc}
\usepackage{lmodern}
\usepackage{xcolor}
\definecolor{greytext}{RGB}{125,125,125}
\usepackage{booktabs,tabularx,array}
\usepackage{enumitem}
\usepackage{titlesec}
\usepackage{fancyhdr}
\usepackage{microtype}
\usepackage[hidelinks]{hyperref}
\hypersetup{pdftitle={The MPX NYC person-place network dataset},pdfauthor={Keletso Makofane}}
\titleformat{\section}{\normalfont\bfseries\Large}{}{0em}{}
\titlespacing*{\section}{0pt}{2em}{0.7em}
\newcommand{\var}[1]{\texttt{#1}}
\begin{document}
\thispagestyle{fancy}
{\LARGE\bfseries The MPX NYC person--place network dataset\par}
\vspace{1em}
{\large Keletso Makofane\par}
{\small Ctrl+F, LLC, New York, NY, USA. ORCID 0000-0001-8493-4238.\par
Correspondence: \href{mailto:keletso@controlf.consulting}{keletso@controlf.consulting}\par}
{\small\color{greytext} 29 December 2026\par}
\vspace{1.2em}

\textbf{Abstract.} This article presents attribute and person--place affiliation data from MPX NYC, an anonymous online survey of LGBTQ+ New Yorkers fielded from 30 August to 22 November 2022, during the mpox outbreak. Participants were adults who identified as transgender, gay, bisexual, queer, or as men who have sex with men, and who lived in or had recently been in New York City. The person file holds 1,494 participants with demographics, recruitment channel, contact counts, and mpox vaccination. The affiliation file holds 768 ties between 590 participants and the places where they reported physical or sexual contact in group settings in the preceding four weeks: private residences, dance parties, sex parties, darkrooms, concerts, theater and sporting events. Each tie records the venue type and whether sex occurred there. Places and homes were located on an interactive map and converted on the device to U.S. Census tract identifiers, so no coordinates or other identifying information were collected. The data form a bipartite person--place network of the kind that public health surveillance rarely observes. They support descriptive network analysis, models of venue mixing and movement across the city, and methods for causal inference with network interference. The data are released under a CC BY-NC 4.0 license.


\section{Introduction}
Routine mpox case surveillance in the United States recorded the demographics, residence, and behavioral characteristics of each person diagnosed. The national case report form had no field for the venues at which exposure occurred (Centers for Disease Control and Prevention, 2022). By contrast, early investigations in Europe associated the outbreak with gatherings: in Madrid, many cases reported attending a sauna in the city or a mass event on Gran Canaria, and private parties also played a role (I\~nigo Mart\'inez et al., 2022).

MPX NYC was designed to observe where people gathered, directly and anonymously. Participants placed their homes and the venues of recent group contact on a map, producing a two-mode network in which people are tied to places. Because a place is shared by many attendees, the projection of this network links participants who never named one another.

Two-mode networks with a public health purpose are scarce in open repositories. Comparable datasets in the Data Exchange Network of \emph{Connections} include the Boston Special Youth Project affiliation network (Young et al., 2017) and the GROW social network data (Gesell et al., 2020). MPX NYC adds a recent, city-scale, health-oriented example collected without identifying information.

\section{Data collection}
MPX NYC was an anonymous, online, cross-sectional survey run in New York City from 30 August to 22 November 2022 by the RESPND-MI collaboration. Eligible participants were at least 18 years old, lived in or had recently been in New York City, and identified as transgender, gay, bisexual, queer, or as men who have sex with men. Full methods are reported in Makofane et al.\ (2025). Of the 1,494 participants, 1,304 (87\%) lived in New York City; the analyses in that report use this subset, and the release includes all 1,494.

\textbf{Recruitment.} A bilingual (English and Spanish) campaign, developed with the RESPND-MI LGBTQ+ Community Forum, ran as paid and donated advertising on Grindr, Instagram, Twitter (X) and digital billboards, and through a toolkit for partner organizations. Responses arrived in two bursts: 30--31 August and 10--11 September 2022 together account for nearly 70\% of the sample (Table~\ref{tab:channel}).

\begin{table}[h]\centering\small
\caption{Participants by recruitment channel.}\label{tab:channel}
\begin{tabular}{lrr}\toprule
Recruitment channel & Participants & Share\\\midrule
Grindr & 845 & 56.6\%\\
Unknown & 308 & 20.6\%\\
Partner toolkit & 158 & 10.6\%\\
Instagram & 117 & 7.8\%\\
Twitter (X) & 66 & 4.4\%\\\midrule
Total & 1,494 & 100\%\\\bottomrule
\end{tabular}\end{table}

\textbf{Instrument.} Data were collected with the MPX NYC Person--Place Network Mapper, a web survey tool built for the study to elicit sensitive spatial and social data within an anonymous survey (Makofane, 2026). It combined standard question formats with two custom components, a place mapper and a link tracer. In place of addresses or ZIP codes, which participants were unlikely to recall, the place mapper let them find locations on an interactive map by business name, landmark, cross street, subway station, neighborhood, etc. Participants first located their home. Those who reported physical or sexual contact in a group setting in the preceding four weeks then marked each such place, and every marker opened questions on the venue type and sexual contact. The tool converted each location to a census block on the participant's device and truncated it to a 2020 U.S.\ Census tract before transmission, so no spatial coordinates reached the study database.

The link tracer let participants share a pre-written message containing a personal survey link through their device's own share menu, so the platform never accessed phone numbers, email addresses or usernames. Fewer than 10 people used it; the study discarded those data, and no person--person ties are included.

\textbf{Ethics.} Participants gave informed consent electronically. The Harvard T.H.\ Chan School of Public Health Institutional Review Board approved the protocol (IRB22-0761). No names, phone numbers, email addresses, IP addresses or contact lists were collected. Each participant received a random public identifier; the crosswalk to an internal identifier was held separately and is not released.

\section{Data description}
The release holds two linked files: a person file with one row per participant (1,494 rows, 23 columns) and an affiliation file with one row per person--place tie (768 rows, 6 columns). The files join on \var{userId}, a random identifier; every participant in the affiliation file appears in the person file.

\textbf{Network.} The affiliation file defines a two-mode network. 590 participants (39.5\%) reported at least one place, naming 1.3 places on average. Places are recorded at census-tract level, giving 374 distinct place tracts; venues within one tract share an identifier. Of the 768 ties, 86\% fall in New York City tracts, as do 87\% of participants' homes. Table~\ref{tab:venue} gives ties by venue type. Participants reported sex at 440 of these places (57\%), no sex at 311, and did not remember at 15.

\begin{table}[h]\centering\small
\caption{Person--place ties by venue type.}\label{tab:venue}
\begin{tabular}{lr}\toprule
Venue type & Ties\\\midrule
Private residence & 305\\ Dance party & 165\\ Something else & 106\\ Sex party & 57\\ Concert & 55\\ Theater or show & 34\\ Darkroom & 29\\ Sporting event & 16\\ Missing & 1\\\midrule
Total & 768\\\bottomrule
\end{tabular}\end{table}

\textbf{Variables.} Table~\ref{tab:vars} lists the variables. The sample is 82\% cisgender men, 53\% White, 18\% Latinx and 12\% Black; 40\% are aged 25--34.

\begin{table}[h]\centering\small
\caption{Variables in the release.}\label{tab:vars}
\begin{tabularx}{\linewidth}{l>{\raggedright\arraybackslash}p{4.2cm}X}\toprule
File & Variable & Content\\\midrule
Both & \var{userId} & Random participant identifier\\
Both & \var{censusTractHome} & 2020 census tract of home (11-digit GEOID)\\
Both & \var{createdAt} & Date of response\\
Person & \var{age} & Six bands, 18--24 to 65+\\
Person & \var{sex}, \var{gender}, \var{genderId} & Sex assigned at birth, current gender, and derived gender modality\\
Person & \var{sexOrientation} & Gay, bisexual, queer, straight, something else\\
Person & \var{race}, \var{raceAsian} \ldots\ \var{raceOther} & Derived race and ethnicity; one indicator per category\\
Person & \var{channel} & Recruitment channel\\
Person & \var{countFriends}, \var{countPhysical}, \var{countSex} & Past four weeks: important queer and trans friends; people with prolonged physical, non-sexual contact; sex partners (the last two excluding group settings)\\
Person & \var{groupSex} & Physical or sexual contact in a group setting, past four weeks\\
Person & \var{travelTime} & Time willing to travel for a hookup, in minutes\\
Person & \var{monkeypoxVaccine} & Mpox vaccination (at least one dose)\\
Person & \var{returnParticipant} & Survey-flow field; ``no'' for every participant\\
Place & \var{censusTractPlace} & 2020 census tract of the place\\
Place & \var{placeType} & Venue type\\
Place & \var{placeSex} & Whether sex occurred there\\\bottomrule
\end{tabularx}\end{table}

\section{Threats to validity}
\begin{itemize}[leftmargin=1.2em,itemsep=0.3em]
\item \textbf{Convenience sample.} Recruitment ran mainly through paid advertising, over half of it on Grindr. The sample is not representative of LGBTQ+ New Yorkers, and channel is associated with reported group contact.
\item \textbf{Timing.} Nearly 70\% of responses arrived in two 48-hour bursts after campaign launches, at the peak of the vaccine rollout. Behavior reported then may differ from behavior later in the outbreak.
\item \textbf{Place resolution.} Places are census tracts, not venues. Two venues in one tract share an identifier, and a single venue may be split if participants placed it on different sides of a tract boundary. Place nodes are therefore tract nodes.
\item \textbf{Self-report and recall.} Venue lists cover the past four weeks and depend on memory. Contact counts contain implausible values (maxima of 99,999 friends and 18,000 physical contacts) that users should trim or cap. Two travel-time values exceed 24 hours.
\item \textbf{No person--person ties.} Link-tracing data were not released. Ties between participants can only be inferred through shared places.
\item \textbf{Residual disclosure risk.} The data are anonymous by design, but home tract with age, race and gender is unique for many participants. Users are asked not to attempt re-identification.
\end{itemize}

\section{Access, format and license}
The data are released as two CSV files with a codebook under a CC BY-NC 4.0 license and archived on Zenodo (Makofane \& RESPND-MI, 2026; \url{https://doi.org/10.5281/zenodo.25738095}). The code that builds every figure at \url{https://mpxresponse.org} is in the report's repository (\url{https://github.com/mpxnyc/mpxnyc.github.io}) and the \var{mpxnyc} R package. Census tract GEOIDs join directly to 2020 TIGER/Line boundaries and to the New York City tract--neighborhood--community district crosswalk included in the package.

Users should cite this article and the dataset DOI. The study and its methods are reported in Makofane et al.\ (2025), within the edited volume \emph{Community and connection} (Makofane, 2026).

\section*{Acknowledgments}
MPX NYC was the work of many hands. My thanks to the RESPND-MI investigators, Jennifer Barnes-Balenciaga, Nicholas Diamond, Elle Lett, Cody Nolan, Martez Smith and Nguyen Tran, and to the study's former investigators. Imran Ansari built the back end of the survey instrument, and Sudipta Saha, Seema Kara, Pedro Carneiro, Nguyen Tran, Robert Pitts, Cody Nolan and Ant\'on Castellanos Usigli helped design it and translate it into Spanish. Christian Urrutia and James Krellenstein of PrEP4All gave the study generous administrative support. Kenneth Mayer, Eric Tchetgen Tchetgen and John Diamond created the conditions for this work, and I was fortunate to develop much of the writing at the Center for Causal Inference at the University of Pennsylvania. I am grateful to the members of the RESPND-MI Community Forum and Reference Group, and, finally, to the LGBTQ+ New Yorkers who gave their time to the survey.

\section*{Funding}
This work was made possible with help from the Harvard University Center for AIDS Research (CFAR), an NIH funded program (P30 AI060354), which is supported by the following NIH Co-Funding and Participating Institutes and Centers: NIAID, NCI, NICHD, NIDCR, NHLBI, NIDA, NIMH, NIA, NIDDK, NINR, NIMHD, FIC, and OAR. The study was also supported by amfAR, Neo4j and the New York State Department of Health. Recruitment was supported by Grindr and the Hub for Health Intervention, UCLA Luskin School of Public Affairs. The content is solely the responsibility of the author and does not necessarily represent the official views of the National Institutes of Health.

\section*{Competing interests}
The author is the founder of Ctrl+F, LLC, which published the report from which these data come.

\section*{References}
{\small\setlength{\parindent}{0pt}\everypar{\hangindent=1.5em\hangafter=1}
Centers for Disease Control and Prevention. (2022). \emph{2022 U.S. monkeypox outbreak short case report form} (OMB No.\ 0920-1011; version of 10 August 2022). \url{https://www.dshs.texas.gov/sites/default/files/IDCU/disease/monkeypox/CDC-CRF-Short-Form-Fillable.pdf}\par
Gesell, S.~B., Sommer, E.~C., \& Barkin, S.~L. (2020). The `GROW Social Network' datasets. \emph{Connections, 40}(1), 123--128. \url{https://doi.org/10.21307/connections-2019.017}\par
I\~nigo Mart\'inez, J., Gil Montalb\'an, E., Jim\'enez Bueno, S., Mart\'in Mart\'inez, F., Nieto Juli\'a, A., S\'anchez D\'iaz, J., Garc\'ia Mar\'in, N., C\'ordoba Deorador, E., Nunziata Forte, A., Alonso Garc\'ia, M., Humanes Navarro, A.~M., Montero Morales, L., Dom\'inguez Rodr\'iguez, M.~J., Carbajo Ariza, M., D\'iaz Garc\'ia, L.~M., Mata Pariente, N., Rumayor Zarzuelo, M., Velasco Rodr\'iguez, M.~J., Arag\'on Pe\~na, A., \ldots\ Arce Arn\'aez, A. (2022). Monkeypox outbreak predominantly affecting men who have sex with men, Madrid, Spain, 26 April to 16 June 2022. \emph{Eurosurveillance, 27}(27), 2200471. \url{https://doi.org/10.2807/1560-7917.ES.2022.27.27.2200471}\par
Makofane, K. (Ed.). (2026). \emph{Community and connection: A study on social connection among LGBTQ+ New Yorkers}. Ctrl+F on behalf of RESPND-MI. \url{https://doi.org/10.5281/zenodo.24263493}\par
Makofane, K., \& RESPND-MI. (2026). \emph{MPX NYC person--place network dataset} (Version 1.0) [Data set]. Zenodo. \url{https://doi.org/10.5281/zenodo.25738095}\par
Makofane, K., Diamond, N., Barnes-Balenciaga, J., Lett, E., Mayer, K., \& Tran, N. (2025). Main report. In K.~Makofane (Ed.), \emph{Community and connection: A study on social connection among LGBTQ+ New Yorkers}. Ctrl+F on behalf of RESPND-MI. \url{https://doi.org/10.5281/zenodo.24263493}\par
Young, J.~T.~N., Decker, S.~H., \& Sweeten, G. (2017). The Boston Special Youth Project affiliation dataset. \emph{Connections, 37}(1--2), 85--88. \url{https://doi.org/10.21307/connections-2017-006}\par}
\end{document}